\documentclass[aps,twocolumn,nofootinbib]{revtex4-2}

\usepackage{amsmath}
\usepackage{amssymb}
\usepackage{amsthm}
\usepackage{bm}

\usepackage{graphicx}
\usepackage{xcolor}
\usepackage[colorlinks=true,hyperfootnotes=true,citecolor=cyan]{hyperref}

\usepackage{pgfplots}
\pgfplotsset{compat=1.18}

\providecommand*{\iu}{\ensuremath{\mathrm{i}}}
\def\diff{\mathrm{d}}

\DeclareMathOperator{\Tr}{Tr}
\DeclareMathOperator{\diag}{diag}
\newcommand{\id}{\mathrm{id}}

\begin{document}

\title{The Schwarzian limit of the hyperbolic quantum rotor}

\author{James Stokes}
\email{stokesjd@umich.edu}
\affiliation{Department of Mathematics, University of Michigan, Ann Arbor, MI, United States of America}

\date{\today}

\begin{abstract}
The quantum mechanics of a nonrelativistic $n$-component particle on hyperbolic space (the hyperbolic quantum rotor) is shown to admit a Schwarzian description in the large-$n$ limit. The Schwarzian field is related to the Lagrange multiplier field enforcing the hyperbolic constraint and a microscopic realization of the Schwarzian bilocal field in terms of rotor degrees of freedom is found. Convergence of the bilocal rotor correlation functions to their Schwarzian counterparts is rigorously established using autoformalization.
\end{abstract}

\maketitle

Striking connections between Schwarzian field theory and particle dynamics in negatively curved spaces have been observed in a variety of settings~\cite{lin2020complexity,mertens2017solving,kitaev2019statistical,yang2019quantum,blommaert2018schwarzian}. Of particular interest is the recent finding that a quantum particle on a high-dimensional compact hyperbolic manifold exhibits a Schwarzian mean density of states and universal signatures of quantum chaos, suggesting a single-system dual of JT gravity \cite{haneder2025beyond}.

This letter establishes a precise Schwarzian description of the hyperbolic quantum rotor (HQR) model in the large-dimension limit. A functional integral analysis relates the Schwarzian field to the Lagrange multiplier enforcing the hyperbolic constraint and identifies a microscopic realization of the Schwarzian bilocal field in terms of the rotor degrees of freedom. 

Since both the HQR model and the Schwarzian theory admit rigorous probabilistic formulations, the large-dimenson limit is amenable to rigorous mathematical analysis. AI-driven autoformalization is employed to establish convergence of correlation functions of the identified bilocal observables to their Schwarzian counterparts.

It is convenient to consider the HQR model and spherical quantum rotor (SQR) model simultaneously. The starting point is the action functional for closed loops of length $\beta > 0$ in $S^{n-1}$ or $H^{n-1}$ with sectional curvature $\kappa = \pm 1$, respectively,
\begin{align}
    S[X] 
    & = 2C \int_0^\beta \eta_{\mu\nu} \dot{X}^\mu \dot{X}^\nu \diff \tau, \\
    \kappa & = X^\mu X^\nu \eta_{\mu\nu}, \\
    \eta_{\mu\nu} & = \diag(\kappa,1,\ldots,1),
\end{align}
where $C>0$. Following \cite{polyakov2015curious}, the constraint is imposed by introducing a Lagrange multiplier field,
\begin{equation}
    S[X,\lambda]
    = 2C \int_0^\beta \big[ \eta_{\mu\nu} \dot{X}^\mu \dot{X}^\nu + \lambda (X^\mu X^\nu \eta_{\mu\nu} - \kappa) \big] \diff \tau.
\end{equation}
Formally integrating out the embedding coordinates then produces an effective action for the Lagrange multiplier,
\begin{align}\label{e:W}
    W[\lambda]
    & = \frac{n}{2} \Tr \log (-\partial_\tau^2 + \lambda) - 2 \kappa C \int_0^\beta \lambda \diff \tau.
\end{align}
For $\kappa = \pm 1$, the effective action restricted to constant configurations is locally maximized at $\lambda = \pm m_\pm^2$ where $m_\pm > 0$ satisfy the following gap equations,
\begin{align}
    m_+ & = \frac{n}{8C}\coth\frac{\beta m_+}{2}, \\
    m_- & = \frac{n}{8C}\cot\frac{\beta m_-}{2}.
\end{align}
In the SQR model, there is a unique mass gap, which admits a finite large-$n$ limit when the ratio $n/C$ is held fixed.

The gap equation for the HQR model, in constrast, admits infinitely many positive solutions. Henceforth, restrict to the lowest branch, satisfying $0 < \beta m_- < \pi$, which maximizes the effective action. Expanding in $1/n$ gives,
\begin{align}
    m_- & = \frac{\pi}{\beta}
    \left[
    1-\frac{16C}{n\beta}
    +O\left(\frac{C^2}{n^2\beta^2}\right)
    \right],
\end{align}
which admits a finite limit as $n \to \infty$ with $C$ fixed.

Next, consider fluctuations about the constant saddle,
\begin{equation}
    \lambda = \kappa m_\kappa^2 + \delta \lambda,
\end{equation}
and define the non-interacting Green function
\begin{equation}\label{e:G0}
    G_0 := (-\partial_\tau^2 + \kappa m_\kappa^2)^{-1}.
\end{equation}
Then the effective action for fluctuations about the constant saddle $\Delta W[\delta\lambda] := W[\kappa m_\kappa^2 + \delta \lambda] - W[\kappa m_\kappa^2]$ is given by
\begin{align}
     \Delta W[\delta\lambda] 
     & = \frac{n}{2} \Tr \log (1 + G_0 \delta \lambda) - 2 \kappa C \int_0^\beta \delta \lambda \diff \tau.
\end{align}
Denote the expansion of $\Delta W$ in powers of the fluctuation field $\delta\lambda$ by
\begin{align}
    \Delta W[\delta \lambda] & = \sum_{k = 0}^\infty \Delta W_k[\delta \lambda], \\
    \Delta W_k[\delta \lambda] & := \frac{1}{k!}\left.\frac{\diff^k}{\diff t^k} \Delta W[t\delta\lambda]\right|_{t=0}.
\end{align}
Then it follows from the gap equation that
\begin{align}
    \Delta W_0 & = 0, \\
    \Delta W_1 & = 0, \\
    \Delta W_2 & = - \frac{n}{4} \Tr (G_0 \delta \lambda G_0 \delta \lambda).
\end{align}
Introducing the orthonormal basis
\begin{equation}
    \langle \tau | j \rangle = \frac{1}{\sqrt{\beta}} e^{\iu \omega_j \tau}, \qquad \omega_j = \frac{2 \pi j}{\beta}
\end{equation}
and the Fourier expansion
\begin{equation}
    \delta \lambda(\tau) = \sum_{k \in \mathbb{Z}} \delta \lambda_k e^{\iu \omega_k \tau}
\end{equation}
one obtains
\begin{align}
    \Delta W_2[\delta\lambda]
    & = -\frac{n\beta}{4} \sum_{k \in \mathbb{Z}} \Pi_k \delta \lambda_k \delta \lambda_{-k},
\end{align}
where
\begin{equation}
    \Pi_k
    = \frac{1}{\beta} \sum_{j \in \mathbb{Z}} \frac{1}{(\omega_j^2 + \kappa m_\kappa^2)(\omega_{j+k}^2 + \kappa m_\kappa^2)}.
\end{equation}
Performing the infinite sum gives,
\begin{align}
    \Pi_0
    & =
    \frac{2C}{n m_\kappa^2} + \frac{\beta}{8m_\kappa^2}\left(\frac{64C^2 m_\kappa^2}{n^2} - \kappa\right), \\
    \Pi_{k \neq 0} & =
    \frac{8\kappa C}{n(\omega_k^2 + 4 \kappa m_\kappa^2)}.
\end{align}
The analysis thus far mirrors \cite{polyakov2015curious}. In order to uncover the Schwarzian structure, it is convenient to perform a field redefinition $(\delta\lambda_0,\{\delta\lambda_k\}_{k \neq 0}) \to (\delta m,\{\delta\phi_k\}_{k \neq 0})$ defined by,
\begin{align}
    \delta \lambda_0 & = 2 \kappa m_\kappa \delta m, \\
    \delta \lambda_k & = \frac{\iu \omega_k}{2}(\omega_k^2 + 4 \kappa m_\kappa^2)\delta\phi_k, \qquad k \neq 0.
\end{align}
Note that the field redefinition is invertible because the gap equation ensures that $\omega_k^2 + 4 \kappa m_\kappa^2 \neq 0$. Plugging back into the effective action for quadratic fluctuations gives,
\begin{equation}\label{e:quad}
    \begin{split}
    \Delta W_2[\delta m, \delta \phi]
    &= -\frac{\kappa C}{2} \int_0^\beta
    \big[ (\delta\phi'')^2
    + 4\kappa m_\kappa^2 (\delta\phi')^2 \big]\diff \tau \\
    &\phantom{{}={}} {-}n \beta m_\kappa^2 \Pi_0 \delta m^2.
    \end{split}
\end{equation}
If $\kappa = -1$, then as $n \to \infty$, the gap $m_- \to \pi / \beta$ and the first line of \eqref{e:quad} converges to the quadratic term in the expansion of the Schwarzian action about the identity field,
\begin{align}
    S_\textrm{Sch}[\phi] &
    = - C \int_0^\beta \left\{ \tan \frac{\pi \phi}{\beta}, \tau \right\}\diff\tau.
\end{align}

The Schwarzian structure persists at the nonlinear level. A convenient way to see this is to exploit a certain symmetry of functional determinants. Consider the Schr\"odinger operator  $L_\sigma = - \partial_\tau^2 + \sigma$ with periodic boundary conditions. Given an orientation-preserving diffeomorphism $\phi$ satisfying
\begin{equation}
    \phi'(\tau) > 0, \qquad \phi(\tau + \beta) = \phi(\tau) + \beta
\end{equation}
define the transformed potential
\begin{equation}
    \sigma_\phi = (\sigma \circ \phi)\phi'^2 - \frac{1}{2} \{ \phi , \tau \}.
\end{equation}
Then
\begin{equation}\label{e:invariance}
    \Tr\log (-\partial_\tau^2 + \sigma_\phi) = \Tr \log (-\partial_\tau^2 + \sigma).
\end{equation}
This invariance follows from a symmetry of the corresponding action functional\footnote{The action $S[X,\sigma] = \frac{1}{2}\int_0^\beta (\dot{X}^2 + \sigma X^2)\diff \tau$ satisfies $S[X_\phi,\sigma_\phi]=S[X,\sigma]$ where $X_\phi = (X \circ \phi)/\sqrt{\phi'}$.} and can be understood as a nonlinear completion of the Korteweg-de Vries (KdV) symmetry discussed in \cite{polyakov2015curious}. Indeed, the infinitesimal form of the transformation is
\begin{equation}
    \delta\sigma = \mathcal{D}_\sigma \epsilon
\end{equation}
where $\mathcal{D}_\sigma$ is the second Hamiltonian operator for KdV,
\begin{equation}
    \mathcal{D}_\sigma = - \frac{1}{2} \partial_\tau^3 + 2 \sigma \partial_\tau + \sigma'.
\end{equation}
The invariance \eqref{e:invariance} can be exploited to eliminate the functional determinant from the effective action \eqref{e:W} by performing the following nonlinear field redefinition $\lambda \to (m,\phi)$ defined by,
\begin{equation}\label{e:cov}
    \lambda = \kappa m^2 \phi'^2 - \frac{1}{2} \{\phi , \tau\},
\end{equation}
where $m > 0$ is any constant. The result is,
\begin{equation}
    W[\lambda] - W[\kappa m^2]
    = -2\kappa C \int_0^\beta \left[\kappa m^2 (\phi'^2-1) - \frac{1}{2} \{\phi , \tau\}\right]\diff\tau.
\end{equation}
As before, consider fluctuations about the constant saddle point $\lambda=\kappa m_\kappa^2$. In terms of the new variables, the fluctuation fields are now
\begin{align}
    m & = m_\kappa + \delta m, \\
    \phi & = \id + \delta\phi.
\end{align}
Then the effective action, expanded to quadratic order in the new fluctuation variables is given by
\begin{equation}
    \begin{split}
    W[\lambda] - W[\kappa m_\kappa^2]
    & = W[\lambda] - W[\kappa m^2] + W[\kappa m^2] - W[\kappa m_\kappa^2], \\
    &= -\frac{\kappa C}{2} \int_0^\beta
    \big[ (\delta\phi'')^2
    + 4\kappa m_\kappa^2 (\delta\phi')^2 \big]\diff \tau \\
    &\phantom{{}={}} {-}n \beta m_\kappa^2 \Pi_0 \delta m^2 + \cdots
    \end{split}
\end{equation}
in  precise agreement with \eqref{e:quad}.

Henceforth, specialize to the HQR model. Parametrizing the Lagrange multiplier as $\lambda_- = - m_-^2 \phi'^2 - \frac{1}{2} \{\phi , \tau\}$ and taking the large-$n$ limit one obtains the full Schwarzian action
\begin{align}
    W[\lambda_-] - W[-m_-^2]
    & \to
    S_\textrm{Sch}[\phi] - S_\textrm{Sch}[\id].
\end{align}
In order to identify the rotor realization of the Schwarzian bilocal, consider the matrix elements of \eqref{e:G0},
\begin{align}
    \langle \tau | G_0 | \tau' \rangle 
    & = - \frac{\cos \left[m_- \left(\frac{\beta}{2} - \min_{n\in \mathbb{Z}}|\tau - \tau' + n\beta|\right)\right]}{2m_- \sin(\beta m_- /2)}.
\end{align}
In the large-$n$ limit this becomes \cite{polyakov2015curious}
\begin{align}
    \lim_{n \to \infty}\langle \tau | G_0 | \tau' \rangle 
    & = - \frac{\beta}{2\pi} \left| \sin \frac{\pi}{\beta}(\tau - \tau') \right|. \label{e:G0_limit}
\end{align}
Now recall that the bilocal field in the Schwarzian theory is defined as
\begin{align}\label{e:Schw_bilocal}
    \mathcal{O}_\phi(\tau,\tau')
    & := \frac{\sqrt{\phi'(\tau)\phi'(\tau')}}{\frac{\beta}{\pi}\bigl\lvert \sin \frac{\pi}{\beta}\big( \phi(\tau) - \phi(\tau') \big) \bigr\rvert}.
\end{align}
Setting $\phi = \id$ gives
\begin{equation}
    \mathcal{O}_{\id}(\tau,\tau') =  \frac{1}{\frac{\beta}{\pi}\bigl\lvert \sin \frac{\pi}{\beta}\big( \tau - \tau' \big) \bigr\rvert},
\end{equation}
which is precisely the inverse of \eqref{e:G0_limit} up to a factor of $-1/2$. Now, because of the normalization of the action, the Green function is related to the Lorentz-invariant two-point correlation function by an additional factor of $4C/n$. This motivates the following natural choice of bilocal field in the HQR model,
\begin{equation}\label{e:HQR_bilocal}
    \mathcal{O}_X(\tau, \tau') := \frac{n}{8C}\frac{1}{-\eta_{\mu\nu} X^\mu (\tau) X^\nu(\tau')}.
\end{equation}

Correlation functions in both the HQR model and Schwarzian field theory admit probabilistic formulations. In the HQR model, fix an arbitrary point $o \in H^{n-1}$ and denote the Hamiltonian $H_n = -\frac{1}{8C}\Delta_{H^{n-1}}$. Then $\langle \cdot \rangle_n$ denotes expectation with respect to the Brownian bridge of duration $\beta$ from $o$ to $o$ associated with the heat kernel of $H_n$. The partition function is given by the diagonal heat kernel $Z_n(\beta) = \langle o | e^{-\beta H_n} | o \rangle$. In Schwarzian field theory, $\langle \cdot \rangle_\textrm{Sch}$ denotes expectation with respect to the normalized measure of Bauerschmidt, Losev and Wildemann \cite{bauerschmidt2024probabilistic, losev2026probabilistic}.

The agreement of partition functions corresponds to the following identity, which has already been established in a different context \cite{haneder2025beyond},
\begin{equation}
    \lim_{n \to \infty} \widehat{Z}_n(\beta) = Z_\textrm{Sch}(\beta),
\end{equation}
where
\begin{equation}
    Z_\textrm{Sch}(\beta) := \left(\frac{2\pi C}{\beta}\right)^{3/2} \exp\left(\frac{2\pi^2 C}{\beta}\right),
\end{equation}
is the Schwarzian partition function and $\widehat{Z}_n(\beta)$ is the normalized partition function of the HQR model, defined as
\begin{align}
    \widehat{Z}_n(\beta) 
    & := \frac{e^{\beta E_{0,n}}}{\mathcal{N}_n} Z_n(\beta),
\end{align}
where
\begin{align}
    E_{0,n}
    := \frac{(n-2)^2}{32C}, \qquad
    \mathcal{N}_n
    := \frac{4\Gamma\big(\frac{n-2}{2}\big)^2}
    {\pi(4\pi)^{(n-1)/2}\Gamma\big(\frac{n-1}{2}\big)}.
\end{align}

\begin{figure}[h]
    \centering
    \includegraphics[width=\columnwidth]{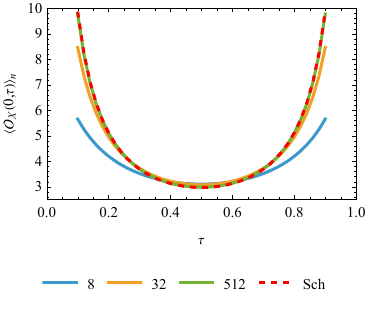}
    \caption{Convergence of the HQR one-point function $\langle \mathcal{O}_X(0,\tau) \rangle_n$ to the Schwarzian limit $\langle \mathcal{O}_\phi(0,\tau) \rangle_\textrm{Sch}$ ($\beta=1$, $C=1/10$).}
    \label{fig:correlator}
\end{figure}

The proposed correspondence between the HQR bilocal \eqref{e:HQR_bilocal} and the Schwarzian bilocal \eqref{e:Schw_bilocal} motivates the following large-$n$ conjecture for their $k$-point correlation functions:  For $k\geq 1$, $\Delta_j >0$ and $\tau_j \not\equiv \tau_j' \pmod{\beta}$,
\begin{align}\label{e:correlator_identity}
    \lim_{n \to \infty} 
    \left\langle
    \prod_{j=1}^k \mathcal{O}_X(\tau_j, \tau_j')^{2\Delta_j}
    \right\rangle_n
    =
    \left\langle
    \prod_{j=1}^k \mathcal{O}_\phi(\tau_j, \tau_j')^{2\Delta_j}
    \right\rangle_\textrm{Sch}.
\end{align}
For small $k$, the above identity can be tested numerically by direct integration. Figure \ref{fig:correlator} illustrates the convergence of the one-point function for $\Delta = 1/2$. A Lean formalization of the statement and proof of \eqref{e:correlator_identity} will be made available at \cite{SchwarzianLean}.

\begin{acknowledgments}
This work was supported in part by a grant of access to OpenAI models through the ChatGPT for Academic Researchers program.
\end{acknowledgments}

\bibliography{references}

\end{document}